\documentclass[a4paper,fleqn]{cas-dc}

\usepackage[authoryear,longnamesfirst]{natbib}

\usepackage{balance} 
\usepackage{enumitem}
\usepackage{subcaption}
\usepackage{algorithm}
\usepackage{algpseudocode}
\usepackage{amsthm}
\usepackage{amsmath}
\usepackage{xcolor}
\usepackage{svg}
\usepackage{orcidlink}
\newtheorem{theorem}{Theorem}
\newtheorem{lemma}{Lemma}

\newtheorem{proposition}{Proposition}

\algrenewcommand\algorithmicensure{\textbf{Output:}}
\algrenewcommand\algorithmicrequire{\textbf{Input:}}
\usepackage{placeins}
\def\tsc#1{\csdef{#1}{\textsc{\lowercase{#1}}\xspace}}
\tsc{WGM}
\tsc{QE}

\begin{document}
\let\WriteBookmarks\relax
\def\floatpagepagefraction{1}
\def\textpagefraction{.001}

\shorttitle{Inference privacy norm}    

\shortauthors{}  

\title [mode = title]{Inference Privacy Norms for  Multi-Agent Coordination}  



%

\author{Puspanjali Ghoshal}[orcid=0000-0002-2324-7001]
\ead{puspanjali.pd@cs.iitr.ac.in}

\author{Rajdeep Niyogi}[orcid=0000-0003-1664-4882]
\cormark[1]
\ead{rajdeep.niyogi@cs.iitr.ac.in}

\affiliation{organization={Department of Computer Science and Engineering, Indian Institute of Technology Roorkee},
            city={Roorkee},
            postcode={247667}, 
            state={Uttarakhand},
            country={India}}

\cortext[1]{Corresponding author}


\begin{abstract}
Multi-agent coordination requires information sharing that may expose private attributes beyond the intended purpose. Existing approaches either regulate disclosure through privacy mechanisms or specify purpose-based access policies, but generally do not integrate purpose-dependent disclosure norms with quantitative, channel-level inference control during coordination. We propose an inference-privacy framework that unifies these aspects by treating the coordination purpose as an explicit constraint on the message-release channel. The framework distinguishes three release norms: permitted, conditionally permitted, and forbidden; and realizes them through norm-specific mechanisms: truthful release, minimum-distortion leakage-constrained release, and uniform release, respectively. We establish theoretical guarantees for history level privacy leakage accumulation, sequential norm compliance and minimum distortion based enforcement of the norms. Further, experiments on synthetic and real-world electricity-consumption datasets have been conducted to evaluate leakage, adversarial attack accuracy, and coordination utility. Comparisons with representative baselines demonstrate enhanced coordination utility with comparable privacy protection while preserving the distinctions in disclosure across the norms.
\end{abstract}





\maketitle
\begin{sloppypar}

\section{Introduction} \label{sec:introduction}
Multi-agent systems (MASs) [\cite{MASSurvey}] increasingly rely on information sharing for coordination. However, information legitimately shared for a task may also enable inference of private attributes that are unrelated to that task. Thus, being authorized to receive information does not necessarily imply being authorized to infer unconditionally from it.

Consider a smart energy management system [\cite{MASElectricityManagement}] in which households share energy-load information with a grid controller for demand balancing. Although such disclosure is legitimate, a sequence of load reports may reveal a household's occupancy pattern and consumption preferences. The controller may be authorized to use the reports for balancing, but not to infer these secondary attributes. The same information may therefore be acceptable for one purpose and unacceptable for another, or subject to different restrictions in different contexts [\cite{nissenbaum2004privacy}]. This illustrates the central distinction between legitimate information sharing and legitimate inference. The example further motivates the notation used in our system model. Each household has a task state $X_i(t)$ and a private attribute $\mathcal{P}_i$, which influences its observable load report $Y_i(t)$. The controller's accumulated information, including received messages, observations, and past actions, is represented by $H_j(t)$. We quantify the resulting exposure of $\mathcal{P}_i$ through the leakage measure $L_{ji}(t)$, building on operational information-leakage measures [\cite{issaMAximalLeakage}] and their pointwise extension [\cite{PMLSara}] conditioned on the context $C(t)$ and coordination purpose $Q(t)$. These quantities support the definition of inference-privacy norms that distinguish permitted, conditionally permitted, and forbidden inferences.

Existing privacy approaches for MASs primarily control or quantify information leakage through communication. 
While such mechanisms can limit an observer's inference capability, they do not inherently specify whether a particular inference is authorized given the recipient, private attribute, context, and purpose. This leaves a gap between information-theoretic exposure and normative authorization. We address this gap by introducing norms [\cite{whatarenorms}], which specify whether a recipient is permitted, conditionally permitted, or forbidden to infer a particular private attribute from legitimately obtained information. For conditionally permitted inferences, the norm additionally specifies an allowable leakage level. Hence, the framework distinguishes between inference capability and inference authorization. The resulting privacy requirement is imposed on the interaction history rather than on an isolated disclosure. This leads to a norm-aware coordination problem: preserve the utility of legitimate coordination while ensuring that the resulting information exposure satisfies the applicable inference-privacy norms. 

Our main contributions are:
\begin{itemize}
    \item We propose a purpose-limited privacy framework for multi-agent coordination that distinguishes permitted, conditionally permitted, and forbidden information releases.
    \item We develop norm-specific mechanisms based on channel-level maximal leakage.
    \item We establish a history-level PML accumulation bound and a sufficient residual-leakage condition that guarantees sequential compliance with a conditionally permitted inference norm.
    \item We evaluate the framework in distributed consensus using synthetic and real-world electricity-consumption data, analyzing attack accuracy, and coordination utility against established privacy baselines.
\end{itemize}
The paper is structured as follows. The related literature is discussed in Section \ref{sec:rel_work}, followed by the system model in Section \ref{sec:system_model}. The methodology is outlined in Section \ref{sec:methodology}, the corresponding theoretical guarantees in Section \ref{sec:theoretical_guarantees} and the experimentation results in Section \ref{sec:expt_results}.

\section{Related Work}\label{sec:rel_work}
Privacy preservation in MASs has been studied through differential privacy [\cite{dworkDP}], secure information sharing [\cite{guo2021secureinfosharing}], and privacy-aware distributed estimation. Differential Privacy (DP) [\cite{kuznetsov2025differentialprivacy}] provides formal guarantees by limiting the distinguishability of outputs under neighboring inputs and has been applied to distributed estimation, optimization, and cooperative decision-making. 
DP primarily protects a defined privacy unit and does not explicitly encode whether information release is appropriate for a particular coordination purpose.

Local privacy mechanisms, such as Randomized Response (RR) [\cite{RR2024}], protect individual disclosures through controlled randomization. While RR is lightweight and suitable for categorical data, its fixed perturbation structure may limit utility and flexibility in heterogeneous multi-agent environments. Adaptive privacy-budget allocation methods, like APBA [\cite{AAMASPG2026}], address this limitation by adjusting privacy budgets according to factors such as uncertainty and agent influence. Nevertheless, these methods primarily regulate perturbation levels rather than explicitly modeling purpose-dependent disclosure permissions. Purpose-based privacy and access-control approaches have also been developed to restrict data access or use according to specified purposes, including recent work that models inference-enabled agents and verifies compliance with purpose-based privacy policies [\cite{kebede2023PurposeAccessControl,riahi5189791purpose}]. However, these approaches primarily address policy specification, access/use authorization, or compliance verification, rather than designing purpose-dependent message-release mechanisms with quantitative inference-leakage guarantees.

Our work addresses this complementary problem by treating purpose as a release constraint at the communication-channel level. We use pointwise maximal leakage to quantify inference exposure and design norm-specific release mechanisms that distinguish permitted, conditionally permitted, and forbidden disclosures within the same multi-agent coordination process.

\section{System Model} \label{sec:system_model}
We consider a distributed MAS represented by a connected communication graph $\mathcal{G}=(\mathcal{V},\mathcal{E})$, where $\mathcal{V}=\{1,\ldots,N\}$ and $(i,j)\in\mathcal{E}$ indicates communication from agent $i$ to agent $j$. Agents interact over discrete time $t\in\{1,\ldots,T\}$ to accomplish a common coordination task. At time $t$, agent $i$ has a task state $X_i(t)$ and a private attribute $\mathcal{P}_i$. The state contains task-relevant information, whereas $\mathcal{P}_i$ denotes an agent-specific attribute, such as a latent goal, preference, or strategy, whose inference may be restricted. Agent $i$ generates an observation $Y_i(t)=h_i\big(X_i(t),\mathcal{P}_i\big)$, where $h_i$ is a function representing the observation model followed by the $i$-th agent. Thus, $\mathcal{P}_i$ may affect observable behavior without being explicitly disclosed. At time $t$, agent $i$ transmits the message
\begin{equation}
M_{ij}(t) = \mu_{ij}\big(Y_i^t,H_i(t-1),C(t),Q(t)\big),
\end{equation}
where $Y_i^t=\{Y_i(1),\ldots,Y_i(t)\}$, $C(t)$ is the interaction context, and $Q(t)$ is the coordination purpose. The message $M_{ij}(t)$ can be a tuple (of size $k \geq 2$) or a real value, depending on the context and purpose. The function $\mu_{ij}(\cdot)$ represents the communication policy of agent $i$, and is a function of the current observation, information history $H_i(t-1)$, context and purpose or the coordination. Messages exchanged according to the coordination protocol are regarded as legitimate task-level information sharing. Legitimacy does not imply unrestricted authorization to infer $\mathcal{P}_i$. The information history available to agent $j$ at time $t$ is
\begin{equation}
H_j(t)= \langle Y_j^{t}, \{M_{\ell j}^{t}:(\ell,j)\in\mathcal{E}\}, A_j^{t-1}, C(t),Q(t) \rangle,
\end{equation}
where $A_j^{t-1}$ denote the set of actions taken by agent $j$ over timesteps $\{1, \ldots, t-1\}$. Thus, $H_j(t)$ captures the information accumulated through observations, communication, and previous actions.

Let $\pi=\langle\pi_1,\ldots,\pi_N\rangle \in \Pi$ be the joint coordination policy and $A_i(t)$ be the action of agent $i$ at timestep $t$. The task utility is
\begin{equation}
U(\pi) \overset{\Delta}{=} \mathbb{E}_{\pi} \left[\sum_{t=1}^{T}u\big(\mathcal{X}(t),A(t)\big) \right],
\end{equation}
where $\mathcal{X}(t)=\langle X_1(t),\ldots,X_N(t)\rangle$ and $A(t)=\langle A_1(t),\ldots,A_N(t) \rangle$ and $u(\cdot,\cdot)$ is the coordination task appropriate utility measure. 
Agent $j$ may infer $\mathcal{P}_i$ from its history, 
thus we quantify the corresponding inference exposure by
\begin{equation}
L_{ji}(t) \overset{\Delta}{=} \mathsf{L}\!\left( \mathcal{P}_i;H_j(t)\mid C(t),Q(t) \right),
\end{equation}
where $\mathsf{L}(\cdot)$ is a non-negative leakage functional. Hence, $L_{ji}(t)$ measures information-theoretic exposure, whereas authorization determines whether that exposure is permitted.

\subsection{Inference-Privacy Norms} \label{sec:norms}
\vspace{1mm}
For source agent $i$, recipient $j$, private attribute $\mathcal{P}_i$, context $c$, and purpose $q$, define an inference-privacy norm as
\begin{equation}
\nu_{ij}^{c,q} \overset{\Delta}{=} \langle \mathcal{P}_i,\mathsf{S}_{ij}^{c,q},\epsilon_{ij}^{c,q} \rangle,
\end{equation}
where $\mathsf{S}_{ij}^{c,q} \in \{\mathsf{P},\mathsf{C},\mathsf{F}\}$,
denotes, respectively, permitted, conditionally permitted, or forbidden inference, and $\epsilon_{ij}^{c,q}\geq0$ is the maximum permissible leakage for a conditionally permitted inference. For $\mathsf{S}_{ij}^{c,q}=\mathsf{C}$, norm compliance requires
\begin{equation}
L_{ji}(t)\leq\epsilon_{ij}^{c,q}.
\end{equation}
For $\mathsf{S}_{ij}^{c,q}=\mathsf{P}$, no additional privacy constraint is imposed, whereas $\mathsf{S}_{ij}^{c,q}=\mathsf{F}$ prohibits the corresponding inference regardless of whether it is computationally possible, that is, $\epsilon_{ij}^{c,q}=0$.

Hence, the central problem is to preserve legitimate coordination while preventing legitimate information exchange from enabling unauthorized inference about private attributes.

\section{Methodology}\label{sec:methodology}

The proposed methodology converts context- and purpose-dependent norms into enforceable constraints. Since inference can accumulate over repeated interactions, privacy is evaluated over the recipient's complete history rather than on individual messages in isolation. The privacy requirement is determined by the purpose and context of the interaction, rather than by a fixed privacy parameter applied uniformly to all communication.
\subsection{History-Level Pointwise Maximal Leakage} \label{subsec:history_leakage}
\vspace{1mm}
The inference exposure of a private attribute is quantified using pointwise maximal leakage (PML) [\cite{PMLSara}], which captures the information gained about a particular private value from a particular realization of the recipient's observation history. For an instantiation of the tuple $\langle \mathcal{P}_i, H_j(t), C(t), Q(t) \rangle$, say $\langle p, h, c, q \rangle$, we define the conditional pointwise leakage as
\begin{equation}
\ell_{ij}(p,h;c,q) \overset{\Delta}{=} \log \frac{ P_{\mathcal{P}_i\mid H_j(t),C(t),Q(t)} (p\mid h,c,q) }{ P_{\mathcal{P}_i\mid C(t),Q(t)} (p\mid c,q)}.
\label{eq:pointwise_leakage}
\end{equation}
The corresponding conditional PML for the realized history $h$ is
\begin{equation}
L_{ji}(h\mid c,q) = \sup_{p\in\mathcal{P}_i} \ell_{ij}(p,h;c,q).
\label{eq:pml_history}
\end{equation}
Thus, $L_{ji}(h\mid c,q)$ measures the largest posterior-to-prior log-likelihood gain about any value of $\mathcal{P}_i$ resulting from the observed history $h$, given the interaction context and coordination purpose. For the realized recipient history $H_j(t)$, we write
\begin{equation}
L_{ji}(t) = L_{ji}\big(H_j(t)\mid C(t),Q(t)\big). \label{eq:pml_realized}
\end{equation}
Unlike a message-level leakage measure, $L_{ji}(t)$ is evaluated with respect to the entire information accumulated by recipient $j$ up to time $t$. Hence, information revealed through multiple individually legitimate communications is jointly accounted for in the privacy constraint. The use of $(C(t),Q(t))$ as side information is essential to the proposed normative formulation: the same inference may be permissible under one purpose or context and restricted under another. Consequently, inference exposure is evaluated relative to the information that is already authorized by the active context and coordination purpose.

\subsection{Norm-Enforcing Communication} \label{subsec:norm_enforcement}
\vspace{1mm}
Agent $i$ generates a message for recipient $j$ through a norm-aware mechanism $\mu_{ij}$. To quantify the utility cost of the transformation, let
\begin{equation}
D:\mathcal{Y}_i\times\mathcal{M}_{ij}\rightarrow\mathbb{R}_{\geq 0}
\end{equation}
be a task-relevant distortion functional satisfying
\begin{equation}
D(y,m)\geq 0, \; \text{and } D(y,m)=0 \; \iff m\equiv y
\end{equation}
whenever the observation and message belong to the same representation space. More generally, when messages are encoded representations of observations, let $\phi_{ij}$ denote the task-relevant representation used for coordination and define
\begin{equation}
D\!\left( Y_i(t),M_{ij}(t) \right) = d_{ij}\!\left(\phi_{ij}(Y_i(t)),M_{ij}(t)\right),
\end{equation}
where $d_{ij}$ is any non-negative distortion measure appropriate to the coordination task. Thus, $D$ quantifies the deviation of the released message from the information required for legitimate coordination.

For a conditionally permitted inference, the norm-enforcing mechanism selects the least-distorting admissible transformation\footnote{$\mathcal{M}_{ij}$ denotes the message space, whereas $\mu_{ij}$ is a message-release mechanism (a mapping from the agent's observations, history, context, and purpose to $\mathcal{M}_{ij}$). Thus, $\mu_{ij}\in\mathcal{M}_{ij}$ is a slight abuse of notation used for compactness; formally, the optimization is over a class of admissible mechanisms whose outputs belong to $\mathcal{M}_{ij}$.}:
\begin{equation}
    \begin{aligned}
    \min_{\mu_{ij}\in\mathcal{M}_{ij}} \quad & D\!\left( Y_i(t), \mu_{ij}\big(Y_i^t,H_i(t-1),C(t),Q(t)\big) \right) \\
    \text{s.t.}\quad & L_{ji}(t;\mu_{ij}) \leq \epsilon_{ij}^{C(t),Q(t)}
    \end{aligned}
    \label{eq:norm_enforcement}
\end{equation}
where $L_{ji}(t;\mu_{ij}(t))$ denotes the history-level PML resulting from the corresponding mechanism choice. Thus, the mechanism intervenes only to the extent required to satisfy the active inference-privacy constraint, while minimizing the resulting distortion of legitimate coordination information. For a permitted inference, the corresponding norm imposes no additional inference-privacy constraint. For a forbidden inference, the mechanism must prevent the prohibited inference from being enabled through the information released under the corresponding context and purpose. 
\subsection{Privacy-Utility Characterization}
\label{subsec:privacy_utility}
\vspace{1mm}
Let $\Pi_{\mathcal N}\subseteq\Pi$ denote the set of coordination policies satisfying all applicable inference-privacy norms. The maximum achievable coordination utility under normative privacy is $U_{\mathcal N}^{\star} = \max_{\pi\in\Pi_{\mathcal N}} U(\pi)$.
Let $U_{\min}$ denote the minimum utility required for successful execution of the coordination task. An admissible policy must therefore satisfy $U(\pi)\geq U_{\min}$ 
while maintaining the norm policies for every $t$. 
The resulting feasible operating region is
\begin{equation}
U(\pi)\geq U_{\min}, \qquad L_{ji}(t) \leq \epsilon_{ij}^{C(t),Q(t)}.
\label{eq:privacy_utility_region}
\end{equation}


The preceding formulation is operationalized by Algorithm~\ref{alg:norm_enforcement}. At each interaction, the algorithm identifies the active context-purpose norm, evaluates the candidate communication with respect to the recipient's accumulated history, and applies the minimum intervention required by the norm. Hence, privacy enforcement is performed at the interaction level while the privacy criterion itself remains history-dependent.

\begin{algorithm}
\caption{Norm-Aware Inference-Privacy Enforcement}
\label{alg:norm_enforcement}
\begin{algorithmic}[1]
\Require $Y_i(t)$, $H_i(t-1)$, $C(t)$, $Q(t)$, active norm $\nu_{ij}^{C(t),Q(t)}$, set of mechanisms $\mathcal{M}_{ij}$, distortion $D$.
\Ensure Released message $M_{ij}(t)$.
\State Determine the active status $\mathsf{S}_{ij}^{C(t),Q(t)}$, say $x$ and the threshold $\epsilon_{ij}^{C(t),Q(t)}$.
\State \textbf{Case:}
\Statex \hspace{\algorithmicindent} $x=\mathsf{P}$: Release observation without modification.

\Statex \hspace{\algorithmicindent} $x=\mathsf{C}$: Select $\mu_{ij}$ according to Equation \ref{eq:norm_enforcement}.

\Statex \hspace{\algorithmicindent} $x=\mathsf{F}$: Select $\mu_{ij}$ satisfying the corresponding forbidden-inference constraint.
\State Send message $M_{ij}(t;\mu_{ij})$.
\State Update $H_j(t)$ with the message sent.
\end{algorithmic}
\end{algorithm}

\section{Theoretical Guarantees} \label{sec:theoretical_guarantees}

This section establishes the theoretical guarantees of the proposed norm-aware inference-privacy framework. We consider a single context-purpose episode in which $C(t)=c,\ Q(t)=q,\ t=1,\ldots,T$, so that the applicable inference-privacy norm remains fixed throughout the episode. This setting isolates the sequential accumulation of inference exposure and provides the basis for history-level norm enforcement. Interactions involving changes in context or coordination purpose can be partitioned into such episodes, with the corresponding norm applied separately within each episode.


\begin{lemma}[History-level PML accumulation]
\label{lem:pml_accumulation}
For a fixed context-purpose episode $(c,q)$, let $h_j(0),h_j(1),\ldots,h_j(t)$ be the successive recipient histories generated by messages $M_{ij}(1),\ldots,M_{ij}(t)$. Then
\begin{equation}
L_{ji}(h_j(t)\mid c,q) \leq L_{ji}(h_j(0)\mid c,q) + \sum_{s=1}^{t}\lambda_{ij}(s),
\label{eq:pml_accumulation}
\end{equation}
where $\lambda_{ij}(s)$ is the pointwise maximal incremental leakage of message $M_{ij}(s)$ conditioned on the recipient history $h_j(s-1)$. In particular, if $L_{ji}(h_j(0)\mid c,q)=0$, then
\begin{equation}
L_{ji}(h_j(t)\mid c,q) \leq \sum_{s=1}^{t}\lambda_{ij}(s).
\label{eq:pml_accumulation_zero}
\end{equation}
\end{lemma}

\begin{proof}
Let $\pi_i(p)=Pr_{\mathcal{P}_i\mid c,q}(p\mid c,q)$ and let $K_{ij}(m,p,h)$ denote the conditional probability of message $m$ given private state $p$, recipient history $h$, and the fixed context-purpose pair $(c,q)$. Define the joint mass recursively by
\begin{equation}
J(p,\emptyset)=\pi_i(p),\; J(p,m::h)=J(p,h)K_{ij}(m,p,h),
\end{equation}
and let
\begin{equation}
H(h)=\sum_{p \in \mathcal{P}_i}J(p,h).
\end{equation}
Thus, whenever $H(h)>0$,
\begin{equation}
Pr_{\mathcal{P}_i\mid H_j,c,q}(p\mid h,c,q)=\frac{J(p,h)}{H(h)}.
\end{equation}

For one history update from $h$ to $(m::h)$, these definitions give
\begin{equation}
\begin{aligned}
    &\frac{Pr_{\mathcal{P}_i\mid H_j,c,q}(p\mid m::h,c,q)}
{Pr_{\mathcal{P}_i\mid c,q}(p\mid c,q)} \\
&= \frac{Pr_{\mathcal{P}_i\mid H_j,c,q}(p\mid h,c,q)}{Pr_{\mathcal{P}_i\mid c,q}(p\mid c,q)}\times \frac{K_{ij}(m,p,h)}{H(m::h)/H(h)}.
\end{aligned}
\end{equation}
Since
\begin{equation}
    K_{ij}(m,p,h) = Pr_{M_{ij}\mid \mathcal{P}_i,H_j,c,q}(m\mid p,h,c,q)
\end{equation}
and

\begin{equation}
    \frac{H(m::h)}{H(h)} = Pr_{M_{ij}\mid H_j,c,q}(m\mid h,c,q),
\end{equation}
we obtain
\begin{equation}
\begin{aligned}
    \frac{Pr_{\mathcal{P}_i\mid H_j,c,q}(p\mid m::h,c,q)} {Pr_{\mathcal{P}_i\mid c,q}(p\mid c,q)} &= \frac{Pr_{\mathcal{P}_i\mid H_j,c,q}(p\mid h,c,q)}{Pr_{\mathcal{P}_i\mid c,q}(p\mid c,q)} \\
    &\times\frac{Pr_{M_{ij}\mid \mathcal{P}_i,H_j,c,q}(m\mid p,h,c,q)}{Pr_{M_{ij}\mid H_j,c,q}(m\mid h,c,q)}.
\end{aligned}
\end{equation}

Taking logarithms and applying this identity successively to
$M_{ij}(1),\ldots,M_{ij}(t)$ yields, for every $p$,
\begin{equation}
\begin{aligned}
&\log\frac{Pr_{\mathcal{P}_i\mid H_j(t),c,q}(p\mid h_j(t),c,q)}{Pr_{\mathcal{P}_i\mid c,q}(p\mid c,q)} \\
& = \log\frac{Pr_{\mathcal{P}_i\mid H_j(0),c,q}(p\mid h_j(0),c,q)}{Pr_{\mathcal{P}_i\mid c,q}(p\mid c,q)}\\ \nonumber
& + \sum_{s=1}^{t}\log \frac{Pr_{M_{ij}(s)\mid \mathcal{P}_i,H_j(s-1),c,q}(M_{ij}(s)\mid p,h_j(s-1),c,q)}{Pr_{M_{ij}(s)\mid H_j(s-1),c,q}(M_{ij}(s)\mid h_j(s-1),c,q)}.\nonumber
\end{aligned}
\end{equation}

Taking the supremum over $p$ 
 and using $\sup_p\sum_s a_s(p)\leq\sum_s\sup_p a_s(p)$ gives
\begin{equation}
L_{ji}(h_j(t)\mid c,q) \leq L_{ji}(h_j(0)\mid c,q) + \sum_{s=1}^{t}\lambda_{ij}(s),
\end{equation}
which proves the result. The zero-initial-leakage statement follows immediately by setting $L_{ji}(h_j(0)\mid c,q)=0$.
\end{proof}


\begin{theorem}[Sequential norm compliance]
\label{thm:sequential_compliance}
Consider a fixed context-purpose episode $(c,q)$ and suppose that
\begin{equation}
L_{ji}(0)\leq\epsilon_{ij}^{c,q}.
\end{equation}
If, at every time $t$, the selected communication mechanism satisfies
\begin{equation}
\lambda_{ij}(t) \leq \epsilon_{ij}^{c,q}-L_{ji}(t-1),
\label{eq:residual_constraint}
\end{equation}
then
\begin{equation}
L_{ji}(t)\leq\epsilon_{ij}^{c,q}, \qquad \forall\,t\in\{1,\ldots,T\}.
\end{equation}
\end{theorem}

\begin{proof}
We prove the result by induction on $t$. At $t=0$,
\begin{equation}
L_{ji}(0)\leq\epsilon_{ij}^{c,q}
\end{equation}
by assumption.

Suppose that
\begin{equation}
L_{ji}(t-1)\leq\epsilon_{ij}^{c,q}.
\end{equation}
By Lemma~\ref{lem:pml_accumulation},
\begin{equation}
L_{ji}(t) \leq L_{ji}(t-1)+\lambda_{ij}(t).
\end{equation}
Using the assumed residual-leakage constraint in \eqref{eq:residual_constraint},
\begin{equation}
\lambda_{ij}(t) \leq \epsilon_{ij}^{c,q}-L_{ji}(t-1),
\end{equation}
and therefore
\begin{equation}
L_{ji}(t) \leq L_{ji}(t-1) + \epsilon_{ij}^{c,q} - L_{ji}(t-1) = \epsilon_{ij}^{c,q}.
\end{equation}
Hence the norm remains satisfied at time $t$. By induction,
\begin{equation}
L_{ji}(t)\leq\epsilon_{ij}^{c,q}
\end{equation}
for every $t\in\{1,\ldots,T\}$. 
\end{proof}

Theorem~\ref{thm:sequential_compliance} provides a direct enforcement rule: the allowable leakage of a new communication is determined by the remaining history-level budget rather than by a fixed per-message privacy parameter. Thus, the mechanism automatically accounts for leakage accumulated through previous legitimate communications.

For a conditionally permitted inference, define the set of norm-compliant communication mechanisms at time $t$ as
\begin{equation}
\mathfrak{F}_{ij}(t) = \left\{ \mu_{ij}\in\mathfrak{M}_{ij}: L_{ji}(t;\mu_{ij}) \leq \epsilon_{ij}^{C(t),Q(t)}
\right\},
\label{eq:feasible_mechanism_set}
\end{equation}
where $\mathfrak{M}_{ij}$ denotes the family of available communication mechanisms and $L_{ji}(t;\mu_{ij})$ is the history-level PML resulting from the use of mechanism $\mu_{ij}$.

\begin{proposition}[Minimum-distortion norm enforcement] \label{thm:minimum_distortion} 
Suppose that $\mathfrak{F}_{ij}(t)\neq\varnothing$ and that the distortion functional $D$ attains its minimum on $\mathfrak{F}_{ij}(t)$. Then there exists a norm-compliant mechanism
\begin{equation}
\mu_{ij}^{\star}(t) \in \arg\min_{\mu_{ij}\in\mathfrak{F}_{ij}(t)} D\!\left( Y_i(t), \mu_{ij}\big( Y_i^t,H_i(t-1),C(t),Q(t) \big) \right).
\end{equation}
Moreover, its resulting distortion satisfies
\begin{equation}
D\!\left(Y_i(t),M_{ij}^{\star}(t)\right)\leq D\!\left( Y_i(t),M_{ij}(t) \right)
\end{equation}
for every $\mu_{ij}\in\mathfrak{F}_{ij}(t)$.
\end{proposition}

\begin{proof}
Since $\mathfrak{F}_{ij}(t)$ is nonempty and $D$ attains its minimum on this set, there exists at least one minimizing mechanism
$\mu_{ij}^{\star}(t)\in\mathfrak{F}_{ij}(t)$. By construction,
\begin{equation}
L_{ji}(t;\mu_{ij}^{\star}(t)) \leq \epsilon_{ij}^{C(t),Q(t)},
\end{equation}
so the resulting communication is norm-compliant.

Furthermore, because $\mu_{ij}^{\star}(t)$ minimizes $D$ over the complete feasible set $\mathfrak{F}_{ij}(t)$, its distortion cannot exceed that of any other feasible mechanism. Hence,
\begin{equation}
D\!\left(Y_i(t),M_{ij}^{\star}(t)\right)\leq D\!\left( Y_i(t),M_{ij}(t) \right)
\end{equation}
for every $\mu_{ij}\in\mathfrak{F}_{ij}(t)$.
\end{proof}

Proposition~\ref{thm:minimum_distortion} formalizes the minimum-intervention principle of the proposed framework. Privacy enforcement does not seek to suppress information indiscriminately; rather, it selects the least-distorting mechanism among those that satisfy the active inference-privacy norm.

Let
\begin{multline}
\Pi_{\mathcal{N}} = \Bigl\{\pi \in \Pi : L_{ji}(t) \leq \epsilon_{ij}^{C(t),Q(t)}, \\
\forall \text{ applicable conditional norm and } t \Bigr\}.
\label{eq:norm_feasible_policy_set}
\end{multline}

Thus, $\Pi_{\mathcal N}$ contains the coordination policies whose induced communication histories satisfy all applicable inference-privacy constraints.

\begin{proposition}[Norm-constrained utility] \label{prop:norm_utility}
If $\Pi_{\mathcal N}\neq\varnothing$, the maximum achievable coordination utility under the specified inference-privacy norms is
\begin{equation}
U_{\mathcal N}^{\star} = \max_{\pi\in\Pi_{\mathcal N}}U(\pi).
\label{eq:norm_utility_guarantee}
\end{equation}
If there exists a policy $\pi^\star\in\Pi_{\mathcal N}$ such that
\begin{equation}
U(\pi^\star)\geq U_{\min},
\end{equation}
then the coordination task is feasible while satisfying the applicable inference-privacy norms.
\end{proposition}

\begin{proof}
By definition, $\Pi_{\mathcal N}$ is the set of feasible coordination policies satisfying the applicable inference-privacy constraints. Therefore, maximizing $U(\pi)$ over $\Pi_{\mathcal N}$ gives the maximum coordination utility achievable under those constraints.

If there exists
\begin{equation}
\pi^\star\in\Pi_{\mathcal N}
\end{equation}
such that
\begin{equation}
U(\pi^\star)\geq U_{\min},
\end{equation}
then $\pi^\star$ simultaneously satisfies the inference-privacy constraints and the minimum utility requirement. Hence, the coordination task is feasible under the specified norms.
\end{proof}

The preceding proposition yields the privacy-utility feasible region
\begin{equation}
U(\pi)\geq U_{\min}, \qquad L_{ji}(t)\leq\epsilon_{ij}^{C(t),Q(t)}
\end{equation}
for every applicable inference relation and every interaction time. In particular, normative privacy is treated as a constraint on the feasible coordination policies rather than as an objective that is optimized at the expense of task performance.

The theoretical results establish the principal properties of the proposed framework. Lemma~\ref{lem:pml_accumulation} shows that pointwise inference exposure accumulates over the recipient's history, even when individual communications appear admissible in isolation. Theorem~\ref{thm:sequential_compliance} then shows that allocating only the residual leakage permitted by the active norm guarantees history-level compliance throughout a fixed context-purpose episode. Proposition~\ref{thm:minimum_distortion} establishes that, whenever a norm-compliant mechanism exists, the proposed enforcement selects a least-distorting mechanism from the available mechanism family. Finally, Proposition~\ref{prop:norm_utility} characterizes coordination as a utility-maximization problem over the norm-compliant policy set. Together, these results establish the central principle of the framework: $\text{authorization} \;\longrightarrow\; \text{history-level inference constraint} \;\longrightarrow\; \text{minimum-distortion enforcement}$ thereby separating what an agent can infer from what the active context-purpose norm permits it to infer.
\section{Experimental Evaluation} \label{sec:expt_results}

We evaluate the proposed framework through two sets of experiments. Section \ref{sec:Part1Results} considers a synthetic MAS containing only constrained agents and investigates the effect of the privacy budget on inference leakage and consensus performance. Section \ref{sec:realdataResults} evaluates the framework using real-world electricity-consumption data. The real-data experiments consist of two parts: (i) a comparison with commonly used privacy mechanisms, and (ii) an analysis of the differentiation achieved by the three purpose norms. All experiments are conducted in a discrete-time multi-agent consensus [\cite{consensusMAS}] setting. The agents communicate through an undirected ring graph, and the consensus gain is fixed at $\kappa=0.25$. Unless stated otherwise, the private attribute is binary, with balanced prior probabilities. The inference attacker observes only the released communication values and attempts to infer the corresponding private attribute.
\subsection{Evaluation under the Constrained (C) Norm}
\label{sec:Part1Results}
\vspace{2mm}
\subsubsection{Synthetic Data and Experimental Configuration}
\vspace{1mm}
The first experiment isolates the behavior of the constrained mechanism in a controlled synthetic setting. We consider a MAS with $N=12$ agents connected through a ring graph. Each agent evolves for $T=100$ discrete time steps, and its initial state is sampled independently from the uniform distribution over $[-1,1]$. At each time step, the observation is generated as:
\begin{equation}
X_i(t) + \alpha(2\mathcal{P}_i-1) + W_i(t),
\end{equation}
where $\alpha=0.4$ and the observation noise $W_i(t)\sim\mathcal{N}(0,\sigma^2)$, with $\sigma=0.3$. The observations are quantized into $K=9$ symbols over the interval $[-3,3]$. The quantized symbols are then processed by the randomized-response channel. The constrained mechanism selects the largest feasible truthful-release probability $q$ from a grid containing $201$ values between $1/K$ and $1$. The selected value must satisfy the channel-level maximal-leakage constraint $\epsilon_C$. We investigate the following privacy-budget values $\epsilon_C \in \{0.1,0.2,0.3,0.4,0.5\}$. For each privacy-budget value, the experiment is repeated over $30$ Monte Carlo runs. The consensus gain, observation noise, private-attribute shift, quantizer resolution, and quantization range remain fixed across the experiments.
\subsubsection{Evaluation Metrics}
\vspace{1mm}
We evaluate the constrained mechanism using the following metrics:

\begin{itemize}
\item \textbf{Consensus error:} the deviation of the privacy-aware consensus trajectory from the corresponding noiseless reference trajectory.
\item \textbf{Inference attack accuracy:} the accuracy of a classifier trained to infer the binary private attribute from the released values.

\end{itemize}

The trajectory-level consensus error is computed using the root-mean-square error between the privacy-aware trajectory and the noiseless reference trajectory. 
The inference attacker uses a standardized logistic-regression classifier. The classifier is trained and evaluated using independently generated samples with balanced private-attribute labels. Attack accuracy is used as an empirical measure of inference exposure, whereas channel-level maximal leakage provides the corresponding theoretical channel-level privacy measure.

\begin{table}
\centering
\begin{tabular}{c|c|c|c} 
\hline 
$\epsilon_C$ & Utility RMSE & Attack Accuracy & Mean PML \\ 
\hline 
0.1 & 0.6833 & 0.5512 & 0.0984 \\ 
0.2 & 0.6435 & 0.6068 & 0.1987 \\ 
0.3 & 0.5757 & 0.6686 & 0.2987 \\ 
0.4 & 0.5617 & 0.7464 & 0.3982 \\ 
0.5 & 0.5571 & 0.8031 & 0.4770 \\ 
\hline
\end{tabular}
\vspace{0.1cm}
\caption{Evaluation of the constrained mechanism on synthetic data.}
\label{tab:synthetic_results}
\end{table}

\subsubsection{Results and Discussion}
\begin{figure}
    \centering
    \includegraphics[width=\linewidth]{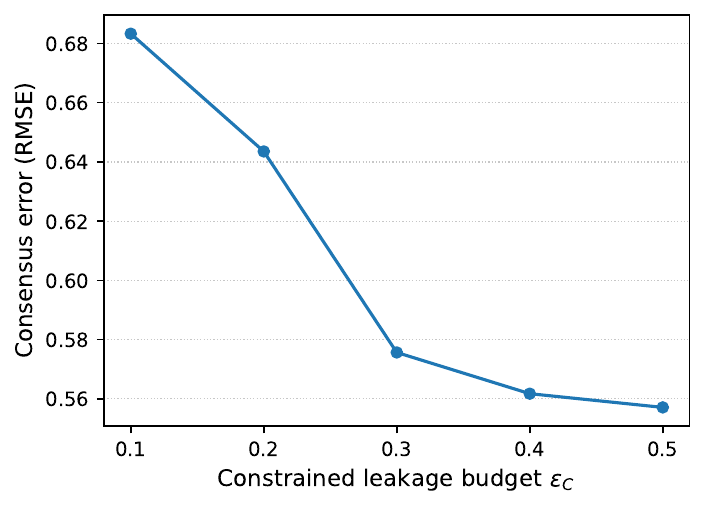}
    \caption{Consensus error under $\mathsf{C}$ norm with varying leakage budget.}
    \label{fig:Part1CE}
\end{figure}

\begin{figure}
    \centering
    \includegraphics[width=\linewidth]{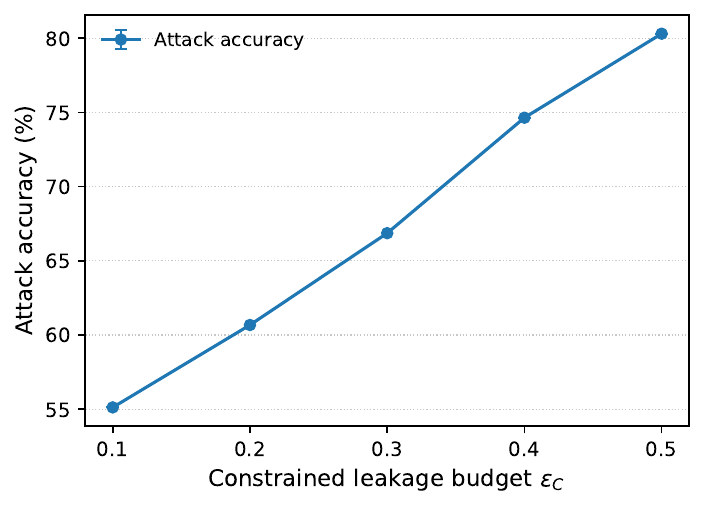}
    \caption{Attack accuracy under $\mathsf{C}$ norm with varying leakage budget.}
    \label{fig:Part1AA}
\end{figure}

\vspace{1mm}
The results demonstrate a linear relationship between the privacy budget and the behavior of the constrained mechanism. Increasing $\epsilon_C$ from $0.1$ to $0.5$ allows the mechanism to retain a larger proportion of the original quantized symbol. The mean maximal leakage increases consistently with the privacy budget. The consensus error varies monotonically with the privacy budget from $0.6833$ at $\epsilon_C=0.1$ to $0.5571$ at $\epsilon_C=0.5$ (Figure \ref{fig:Part1CE}). The empirical attack accuracy also increases from approximately $55.1\%$ at $\epsilon_C=0.1$ to approximately $80.3\%$ at $\epsilon_C=0.5$ (Figure \ref{fig:Part1AA}). As the mechanism preserves more information about the original quantized symbol, the released value becomes more informative about the private attribute and for the distributed task. Overall this verifies that the constrained mechanism provides controllable channel-level leakage while allowing the release to be adjusted according to the privacy requirement.
\subsection{Evaluation with Real-World Data}
\label{sec:realdataResults}
\vspace{2mm}
\subsubsection{Real-World Dataset and Data Preprocessing}
\vspace{1mm}
The second part of the evaluation uses the UCI Electricity Load Diagrams 2011-2014 dataset [\cite{ElectricityLoadData}]. The dataset contains time-series electricity-consumption measurements from multiple consumers. We use the dataset to construct a real-data MAS in which each consumer corresponds to one agent.

The data are first parsed using the timestamp column and the consumer-specific load measurements. Consumers with insufficient global observations, zero variance, or zero total consumption are removed. From the remaining consumers, a candidate pool of highly active consumers is constructed. We then identify a common contiguous time window containing $100$ time steps and select $30$ consumers with sufficient observation coverage and high aggregate activity within that window.

The selected data block contains $30$ consumers and $100$ time steps. The selected interval extends from [\texttt{2013-07-08 19:15:00}] to [\texttt{2013-07-09 20:00:00}.] The selected block has complete observation coverage, and no interpolation is required for the final selected data. Each consumer's trajectory is normalized independently to the interval $[-3,3]$. Independent normalization prevents consumers with larger absolute consumption values from dominating the consensus dynamics.

The resulting real-data MAS contains $N=30$ agents connected through a ring graph. The experiment runs for $T=100$ time steps, with consensus gain $\kappa=0.25$. Ten agents are assigned to each purpose norm, resulting in an equal distribution of the three norms. The binary private attributes are also balanced, with $15$ agents assigned to each attribute value.
\subsubsection{Common Experimental Parameters}
\vspace{1mm}
For the real-data experiments, the observations are quantized into $K=9$ symbols over the range $[-4,4]$. The Gaussian observation noise has standard deviation $\sigma=0.3$, and the private-attribute-dependent shift is $\alpha=0.4$. The constrained agents use the leakage threshold $\epsilon_C=0.25$. For the baseline mechanisms, the corresponding privacy parameter is fixed at $0.5$ according to the parameterization of each mechanism. Because these parameters have different mathematical interpretations, they are not treated as equivalent formal privacy guarantees. Instead, the comparison evaluates the resulting utility and empirical inference resistance under the respective mechanism configurations. Each experiment is repeated over $30$ Monte Carlo runs. The noiseless reference trajectory is generated by applying the consensus update directly to the normalized data without privacy-induced release perturbations. Utility is measured using the trajectory RMSE.
\subsection{Comparison with Privacy Baselines} \label{sec:BaselineCompare}
\vspace{2mm}
\subsubsection{Baseline Mechanisms}
\vspace{1mm}
We compare the complete purpose-aware system against three baseline mechanisms: differential privacy (DP), randomized response (RR), and adaptive privacy-budget allocation (APBA).

\begin{itemize}
\item \textbf{DP [\cite{kuznetsov2025differentialprivacy}]:} The DP baseline adds Laplace noise to the continuous observation. The noise scale is determined using a sensitivity proxy based on the private-attribute-dependent shift and the fixed baseline privacy parameter.

\item \textbf{RR [\cite{RR2024}]:} The RR baseline applies a fixed $K$-ary randomized-response channel. Its truthful-release probability is determined by the baseline privacy parameter and the number of quantization symbols.

\item \textbf{APBA [\cite{AAMASPG2026}]:} The APBA baseline uses an uncertainty-dependent local privacy budget. In the implemented baseline, the local uncertainty is estimated from the observation noise and the magnitude of the current state, and the resulting budget determines the scale of the Laplace perturbation.

\end{itemize}
All baselines are evaluated using the same consensus topology, time horizon, initial state, and real-data block.
\subsubsection{Evaluation Procedure}
\vspace{1mm}
For each of the four methods, we calculate the trajectory utility RMSE and final utility RMSE over $30$ Monte Carlo runs. We also evaluate inference attack accuracy using a common classifier architecture, namely a pipeline consisting of standardization and logistic regression.

The $\mathsf{P/C/F}$ system is heterogeneous because different agents apply different release policies according to their assigned purpose norms. In contrast, each baseline applies a common mechanism to all agents. Consequently, the baseline comparison is intended to provide contextual evidence regarding the behavior of the proposed framework rather than establish a direct dominance claim across mechanisms with different disclosure semantics.
\subsubsection{Results}
\vspace{1mm}

\begin{table}
\centering
\begin{tabular}{l|c|c|c} 
\hline 
Method & Utility RMSE & Attack Accuracy & Mean PML \\ 
\hline 
$\mathsf{P/C/F}$ & 2.0458 & 0.5148 & 0.2477 \\ 
RR & 2.1491 & 0.5052 & -- \\ 
DP & 3.6059 & 0.5436 & -- \\ 
APBA & 3.9377 & 0.5296 & -- \\ \hline
\end{tabular}
\vspace{0.1cm}
\caption{Comparison with baselines on the real-world data.}
\label{tab:real_baseline_results}
\end{table}

\begin{figure}
    \centering
    \includegraphics[width=\linewidth]{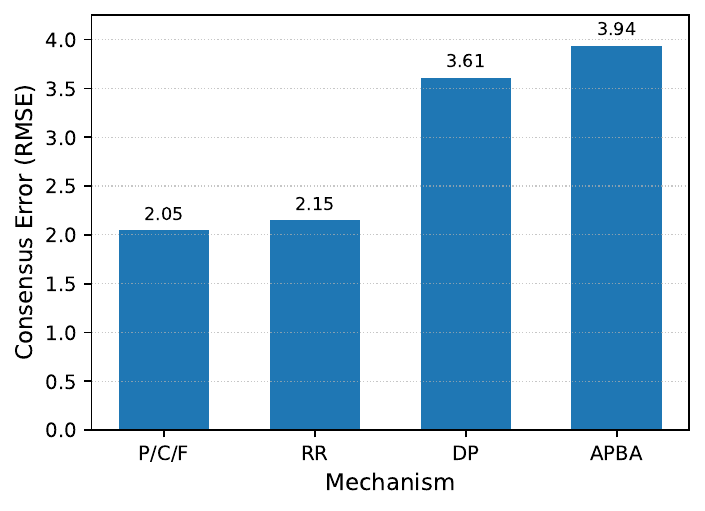}
    \caption{Consensus Error Comparison}
    \label{fig:Part2ACE}
\end{figure}

\begin{figure}
    \centering
    \includegraphics[width=\linewidth]{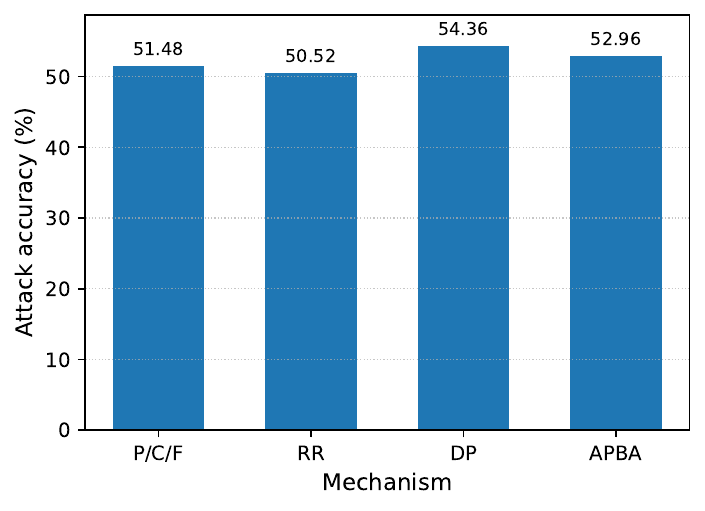}
    \caption{Attack Accuracy Comparison}
    \label{fig:Part2AAA}
\end{figure}

The overall results are summarized in Table~\ref{tab:real_baseline_results}. The $\mathsf{P/C/F}$ system obtains a consensus utility RMSE of approximately $2.046$ with the corresponding value for RR being approximately $2.149$. The DP and APBA baselines produce larger trajectory and errors in the evaluated configuration (Figure \ref{fig:Part2ACE}). The attack accuracy of the P/C/F system is approximately $51.5\%$, compared with approximately $50.5\%$ for RR, $54.4\%$ for DP, and $53.0\%$ for APBA (Figure \ref{fig:Part2AAA}). The overall P/C/F results combine permitted, constrained, and forbidden agents, and therefore do not represent a single uniform privacy mechanism.

The purpose of this section is to examine the behavior of the proposed framework in comparison with representative baselines under the same consensus setting. A more detailed analysis of the privacy differentiation within the P/C/F system is presented in the next section.

\subsection{Differentiation Across Purpose Norms}
\label{sec:part2BResults}
\vspace{2mm}
\subsubsection{Experimental Design}
\vspace{1mm}
This section evaluates the three purpose norms separately within the same real-data MAS. The agents are divided into three groups of equal size, with $10$ agents assigned to each norm. All agents continue to participate in the same consensus process, including agents belonging to norms other than the norm currently being analyzed.

For each norm, we report utility RMSE, empirical attack accuracy, mean channel-level maximal leakage. This analysis allows the release behavior of each norm to be examined independently rather than being concealed by aggregate statistics over the complete agent population.
\subsubsection{Results}

\begin{figure}
    \centering
    \includegraphics[width=\columnwidth,keepaspectratio]{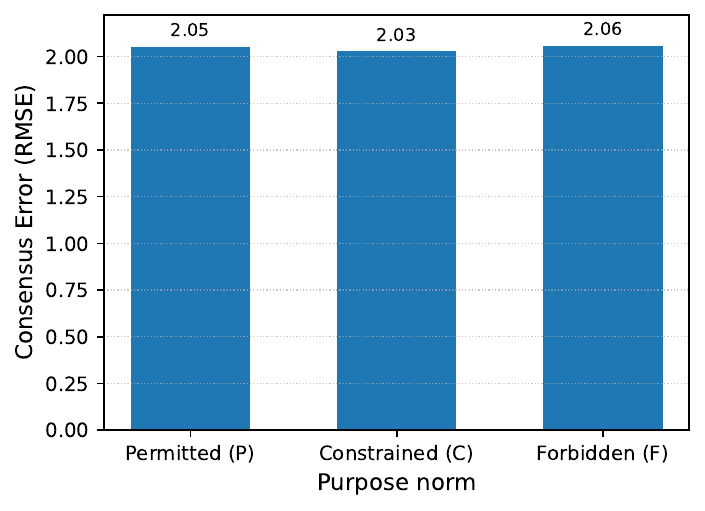}
    \caption{Consensus Error Split of $\mathsf{P/C/F}$.}
    \label{fig:Part2BCE}
\end{figure}

\begin{figure}
    \centering
    \includegraphics[width=\columnwidth,keepaspectratio]{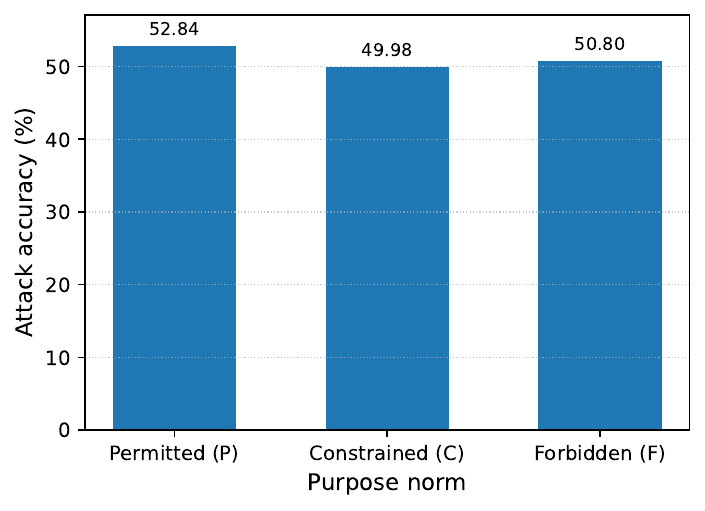}
    \caption{Attack Accuracy Split of $\mathsf{P/C/F}$.}
    \label{fig:Part2BAA}
\end{figure}

\begin{table}
\centering
\begin{tabular}{l|c|c|c} 
\hline 
Norm & Utility RMSE & Attack Accuracy & Mean PML \\ 
\hline 
$\mathsf{P}$ & 2.0534 & 0.5284 & 0.4961 \\ 
$\mathsf{C}$ & 2.0276 & 0.4998 & 0.2487 \\ 
$\mathsf{F}$ & 2.0581 & 0.5080 & 0.0000 \\ 
\hline
\end{tabular}
\vspace{0.1cm}
\caption{Differentiation of the norms on the real-world data.}
\label{tab:pcf_differentiation}
\end{table}
\vspace{1mm}
The results are presented in Table~\ref{tab:pcf_differentiation}. The three norms induce distinct behaviors. As shown in Figure \ref{fig:Part2BCE}, permitted agents truthfully release their quantized symbols, yielding mean maximal leakage of approximately $0.496$. Constrained agents satisfy the threshold $\epsilon_C=0.25$, achieving mean maximal leakage of approximately $0.249$. Forbidden agents use a uniform output channel, resulting in zero PML. The corresponding attack accuracies are $52.8\%$, $50.0\%$, and $50.8\%$, respectively (Figure \ref{fig:Part2BAA}), with the latter two remaining close to random guessing. Attack accuracy need not follow the ordering of maximal leakage, as it depends on the classifier, evaluation sample, and released-value distribution, whereas maximal leakage is a worst-case channel-level measure. The two metrics therefore provide complementary privacy assessments. The initial utility RMSE values for the $\mathsf{P/C/F}$ groups are approximately $2.053$, $2.028$, and $2.058$, respectively. Their similarity reflects the propagation of individual release effects through the shared consensus network; consequently, utility need not be strictly ordered by privacy protection.

\subsection{Discussion of Experimental Findings} \label{sec:resultDiscuss}
\vspace{1mm}
The experiments provide evidence for three properties of the proposed framework. First, the synthetic experiment shows that the constrained mechanism provides adjustable control over channel-level maximal leakage through the privacy budget. Second, the real-data baseline comparison evaluates the behavior of the complete heterogeneous system under a common consensus setting. Third, the norm-specific real-data analysis verifies the differentiation between permitted, constrained, and forbidden communication channels. 
\section{Conclusion}
This paper presented a purpose-limited inference-privacy framework for distributed coordination based on three release norms. By integrating maximal leakage with norm-specific release mechanisms, the framework enables differentiated privacy protection within a shared coordination process. Theoretical analysis established leakage control for constrained releases. Experiments on synthetic and real-world data demonstrate that the framework provides controllable channel-level leakage while preserving consensus utility. The real-data results further show clear differentiation among the $\mathsf{P}$, $\mathsf{C}$, and $\mathsf{F}$ norms, with mean PML values of approximately $0.496$, $0.249$, and $0$, respectively. Future work will investigate adaptive purpose transitions, dynamic trust relationships, and privacy-aware coordination in larger and time-varying multi-agent networks.
\balance
\bibliographystyle{cas-model2-names}

\bibliography{cas-refs}


    
\end{sloppypar}
\end{document}